\documentclass[pra,twocolumn,superscriptaddress,amsmath,amssymb,floatfix]{revtex4-2} 
\usepackage{graphicx} % Include figure files
\usepackage{bm}       % bold math
\usepackage[colorlinks=true,linkcolor=blue,urlcolor=blue,citecolor=blue,linkcolor=blue,pdfstartview=FitH]{hyperref}

\usepackage{enumerate}
\usepackage{amsmath}
\usepackage{xcolor}
\usepackage{soul}
\usepackage{cases}
\usepackage{microtype}
\usepackage{siunitx}
\usepackage{subdepth}
\usepackage[utf8]{inputenc}
\usepackage[T1]{fontenc}
\usepackage{txfonts} %PRA-like font (math)

\begin{document}

\title{Wave-like transport of a memory-driven active particle in periodic and disordered media}

\author{Vasanth Visweswaran}\email{vv3241@princeton.edu}
\affiliation{Department of Physics, Princeton University,
Princeton, NJ 08544, USA}
\author{Rahil N. Valani}\email{rahil.valani@physics.ox.ac.uk}
\affiliation{Rudolf Peierls Centre for Theoretical Physics, Parks Road,
University of Oxford, OX1 3PU, United Kingdom}

\begin{abstract}
We investigate the emergence of wave-like transport in a one-dimensional memory-driven active particle, inspired by the walking-droplet system, whose self-propulsion arises from interaction with its self-generated wave field. Using a Lorenz-like model, we examine particle transport through an array of localized Gaussian barriers with periodic or disordered spatial arrangements. In periodic landscapes, we identify alternating bands of enhanced transmission and reflection in the parameter space of barrier spacing and memory timescale. The spacing between successive reflection bands closely agrees with the characteristic wavelength of the particle's intrinsic speed oscillations, providing a dynamical explanation for interference. Introducing positional disorder leads to spatial confinement, reduced penetration distances and an approximately exponential decay of transmission probability with array length. These findings reveal striking parallels with hydrodynamic quantum analogues of Bragg reflection and Anderson localization. Crucially, these phenomena emerge when the external potential acts directly on the particle without modifying its wave-generation mechanism. Our results suggest that wave-like transport may emerge more generally in active particles with internal propulsion dynamics.
\end{abstract}

\maketitle
\section{Introduction}
Active particles are nonequilibrium entities that extract
energy from their surroundings and convert it into directed
motion~\cite{doi:10.1146/annurev-conmatphys-070909-104101,Bechinger2016}.
They encompass a broad range of living and synthetic systems,
from motile microorganisms such as bacteria and algae to
self-propelled colloids and robots~\cite{Gompper_2020,Bechinger2016}.
Their persistent activity, coupled with interactions with
structured, crowded or disordered environments, can give
rise to rich transport phenomena, including rectification,
trapping, clogging and anomalous transport
~\cite{Bechinger2016,Reichhardt2014}.
Understanding transport through such complex landscapes
is therefore an important problem in active-matter physics,
with the resulting dynamics determined by both the
environment and the underlying propulsion mechanism.
Of particular interest are active systems with memory,
in which the particle's past trajectory influences its
subsequent motion, giving rise to transport behaviours
beyond those of conventional memoryless active-particle
models.

A canonical example of a memory-driven active system is
provided by walking droplets~\cite{Couder2005,Couder2005WalkingDroplets}.
In this system, a millimetric liquid droplet repeatedly
bounces on the surface of a vertically vibrated liquid
bath and, above a threshold forcing amplitude, can
sustain horizontal motion. Each impact generates a
localized surface wave that subsequently influences
the droplet's motion, giving rise to a self-propelled
wave--particle entity (WPE).
As the forcing approaches the Faraday threshold,
the generated waves decay increasingly slowly,
and the droplet becomes influenced by waves produced
along its past trajectory, giving rise to path memory
~\cite{Bush2020review,Rahman2020review}.
This coupling between the droplet and its self-generated
wave field produces complex history-dependent dynamics
and has enabled a range of hydrodynamic quantum
analogues, including diffraction, tunnelling,
orbit quantization and interference~\cite{Bush2020review}.

The path memory of WPEs naturally leads to
integro-differential equations of motion, in which
the horizontal force depends on the wave field
accumulated along the particle's past trajectory
~\cite{Oza2013,Rahman2020review}.
Although physically intuitive, such descriptions
can make systematic exploration of parameter space
and initial conditions computationally demanding.
Generalized pilot-wave models provide a reduced
framework that retains the essential ingredients
of walking dynamics---particle inertia, dissipation,
wave-mediated propulsion and path memory---while
avoiding many details of the full hydrodynamic
system~\cite{Bush2015}.
In one dimension, suitably chosen wave forms allow
the memory integral to be transformed into a
finite-dimensional system of ordinary differential
equations, giving rise to Lorenz-like dynamical
systems~\cite{Durey2020lorenz,ValaniUnsteady,Valani2022,phdthesismolacek}.
These reduced models provide an efficient framework
for investigating memory-driven transport and
external forcing using tools from nonlinear dynamics.

The interaction of WPEs with structured environments has revealed several striking analogues of wave transport. Walking droplets can cross localized barriers in a manner reminiscent of quantum tunnelling~\cite{Eddi2009,tunnelingnachbin,tunneling2020,hubert2017,CARMIGNIANI2014237,Papatryfonos2022}. Periodic environments can also give rise to interference effects, such as Bragg reflection, in which constructive interference between waves scattered by a periodic structure leads to enhanced reflection and suppressed transmission. This phenomenon is widespread in wave physics, occurring in systems ranging from electromagnetic waves in periodic optical media to acoustic waves in phononic crystals and surface water waves propagating over periodic bottom topography~\cite{MartinezSala1995,Davies1984}. A hydrodynamic analogue of Bragg reflection was demonstrated by Vandewalle \textit{et al.}~\cite{Vandewalle2019}, who experimentally investigated walking droplets over a periodic array of submerged features and observed strong suppression of droplet transport when the lattice spacing approached half the Faraday wavelength.

Disordered environments provide a complementary setting for investigating the influence of spatial structure on wave transport. Originally introduced in the context of electron transport in disordered solids, Anderson localization arises from interference between multiply scattered waves, leading to spatial localization and suppression of long-range propagation~\cite{Anderson1958}. This phenomenon is not restricted to quantum systems and has been extensively investigated in classical wave systems, including light propagating through disordered optical media and ultrasonic waves in disordered elastic structures~\cite{Wiersma1997,Hu2008}. A hydrodynamic analogue was recently demonstrated by Abraham \textit{et al.}~\cite{Abraham2024}, who observed Anderson-like localization of walking droplets propagating over disordered submerged topography. In these experiments, spatial variations in bath depth modify the droplet-generated wave field, giving rise to disordered wave-mediated interactions that suppress long-range transport and produce spatially localized particle trajectories.

Bragg reflection and Anderson localization thus represent general wave phenomena arising from the interaction of waves with periodic and disordered environments, respectively. Their hydrodynamic analogues demonstrate that similar transport signatures can also emerge in classical wave--particle systems. In both walking-droplet experiments discussed above, however, the submerged topography modifies the droplet-generated wave field directly. Inspired by these hydrodynamic analogues, we ask whether similar interference and localization phenomena can emerge more generally in memory-driven active particles through their interaction with external potentials, without requiring direct scattering of an associated wave field.

% These studies establish that periodic and disordered
% landscapes can produce hydrodynamic quantum analogues
% of Bragg reflection and Anderson localization.
% In both experimental settings, however, the submerged
% topography influences the wave field generated by
% the droplet. This raises a complementary question:
% can analogous interference and localization phenomena
% emerge when periodic and disordered potentials act
% directly on a classical active particle, without
% modifying its self-generated wave field?

To explore this possibility, we adopt a one-dimensional Lorenz-like model inspired by walking-droplet dynamics and investigate the transport of a memory-driven active particle through an array of localized Gaussian barriers.
We first consider a periodic array of Gaussian
barriers and examine the stationary states,
their stability and the resulting transport dynamics.
In particular, we investigate the emergence of
alternating transmission and reflection bands
and relate their characteristic spacing to the
intrinsic velocity oscillations of the WPE,
providing a dynamical interpretation of
Bragg-like interference.
We then introduce positional disorder into
the Gaussian array and investigate the resulting
suppression of long-range transport through
penetration statistics and transmission attenuation.
The reduced model thus provides a controlled
setting for exploring how internal path memory
and external spatial structure combine to
generate interference and localization-like
transport in a classical active system.

The paper is organized as follows.
In Sec.~\ref{sec:theory}, we formulate the WPE model
in an external Gaussian potential and reduce its
memory-dependent dynamics to a Lorenz-like system
of ordinary differential equations.
In Sec.~\ref{sec:periodic-stability}, we characterize
the stationary states of the periodic system and
analyze their linear stability.
In Sec.~\ref{sec:periodic-transport}, we investigate
transport through periodic Gaussian arrays, focusing
on Bragg-like interference and transport suppression.
In Sec.~\ref{sec:disorder}, we introduce positional
disorder and examine the resulting confinement,
penetration statistics and transmission attenuation.
Finally, in Sec.~\ref{sec:discussion}, we discuss
the broader implications for memory-driven active
particles and hydrodynamic quantum analogues.

\begin{figure*}[t]
    \centering
    \includegraphics[width=\textwidth]{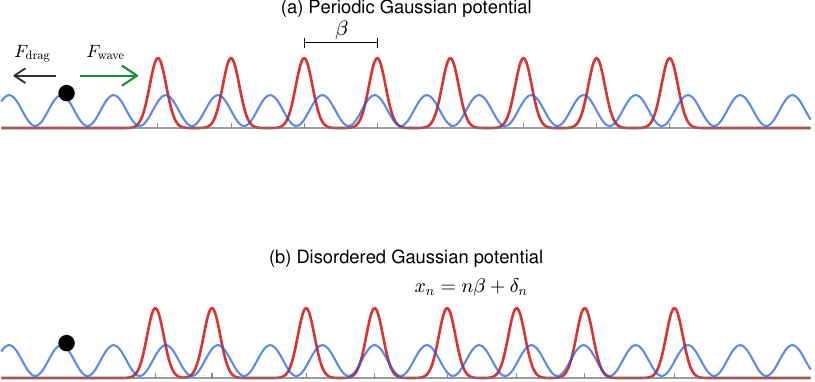}
\caption{\label{fig:schematic}
Schematic of a memory-driven wave--particle entity (WPE)
moving through an external Gaussian potential.
(a) Periodic array of identical Gaussian barriers
(red) with uniform spacing $\beta$.
(b) Positionally disordered array in which the barrier
centres are displaced according to
$x_n=n\beta+\delta_n$, while their heights and widths
remain unchanged.
In both cases, the particle (black) interacts with
its self-generated wave field (blue), which provides
the history-dependent propulsive force
$F_{\mathrm{wave}}$, opposed by an effective drag
force $F_{\mathrm{drag}}$.
The external potential acts directly on the particle,
leaving the wave-generation mechanism unchanged.}
\end{figure*}

\section{Theoretical model}\label{sec:theory}

\subsection{Active particle model}

In the walking-droplet system, a droplet repeatedly impacts the surface of a vertically vibrated liquid bath, generating localized standing waves that decay over time. At each subsequent impact, the droplet interacts with the slope of the accumulated wave field, producing a horizontal impulse that can sustain its motion against dissipation. Since the wave field retains contributions from previous impacts, the resulting propulsion depends on the droplet's past trajectory, giving rise to path memory. 

The vertical bouncing occurs on a much faster timescale than the horizontal motion. We therefore adopt a stroboscopic description in which the rapid bouncing dynamics are averaged over the bouncing period, replacing the sequence of discrete horizontal impulses with an effective continuous wave-mediated force. This approximation allows us to focus on the slow horizontal evolution of the wave--particle entity while retaining the essential effects of wave-mediated propulsion, dissipation and path memory.

We consider a one-dimensional, stroboscopic pilot-wave description of a walking droplet~\cite{Oza2013} subject
to an external potential $V(x)$. The horizontal motion is governed by inertia,
dissipation, the propulsive force arising from the droplet's self-generated wave
field, and the external force $-\partial_x V$. Denoting the horizontal droplet
position by $x_d(t)$ and the stroboscopically averaged wave field by $h(x,t)$,
the dimensional equation of motion is
\begin{equation}
\label{eq:newton}
m\ddot{x}_d+D\dot{x}_d
=
-F\left.\frac{\partial h}{\partial x}\right|_{x=x_d(t)}
-\left.\frac{dV}{dx}\right|_{x=x_d(t)},
\end{equation}
where $m$ is the droplet mass, $D$ is an effective drag coefficient and $F$
sets the strength of the wave-mediated forcing. Importantly, the external
potential acts directly on the particle and does not directly modify its self-generated
wave field.

Following Oza \textit{et al.}~\cite{Oza2013}, the rapidly bouncing droplet is
treated as a continuous moving source of waves. For a general spatial wave form
$W(x)$, the accumulated wave field is written as
\begin{equation*}
%\label{eq:wave-general}
h(x,t)=\frac{1}{k_FT_F}\int_{-\infty}^{t}
W\!\left(k_F[x-x_d(s)]\right)
e^{-(t-s)/(T_F\mathrm{Me})}\,ds ,
\end{equation*}
where $T_F$ and $k_F$ are the Faraday period and wavenumber, respectively, and
$\mathrm{Me}$ is the dimensionless memory parameter. The exponential kernel
weights the droplet's past trajectory over the characteristic memory time
$T_F\mathrm{Me}$, so that increasing $\mathrm{Me}$ increases the influence of
past motion on the present dynamics.

This results in the following integrodifferential equation of motion:
\begin{align}
\label{eq:general-dimensional}
m\ddot{x}_d+D\dot{x}_d
=&
-\frac{F}{T_F}\int_{-\infty}^{t}
W'\!\left(k_F[x_d(t)-x_d(s)]\right)
e^{-(t-s)/(T_F\mathrm{Me})}\,ds\\ \nonumber
&-\left.\frac{dV}{dx}\right|_{x=x_d(t)},
\end{align}
where $W'$ denotes differentiation with respect to the argument of $W$.
% This generalized pilot-wave equation retains the essential ingredients of
% walking dynamics---particle inertia, dissipation, wave-mediated propulsion and
% path memory---while allowing the external landscape to be prescribed
% independently~\cite{Bush2015,Valani2022}.

For the present study, we adopt the sinusoidal wave form
%\begin{equation*}
%\label{eq:cos-wave}
$W(x)=\cos x$,
%\end{equation*}
which provides a minimal one-dimensional representation of the spatially oscillatory wave field while retaining the essential mechanism of wave-mediated propulsion underlying walking dynamics~\cite{Durey2020lorenz,Valani2022}. Since $W'(x)=-\sin x$,
\eqref{eq:general-dimensional} becomes
\begin{align}
\label{eq:forced-dimensional}
m\ddot{x}_d+D\dot{x}_d
=&
\frac{F}{T_F}\int_{-\infty}^{t}
\sin\!\left(k_F[x_d(t)-x_d(s)]\right)
e^{-(t-s)/(T_F\mathrm{Me})}\,ds\\ \nonumber
&-\left.\frac{dV}{dx}\right|_{x=x_d(t)}.
\end{align}
The sinusoidal wave form is particularly convenient because the memory integral
can be represented exactly by a finite set of auxiliary variables, reducing the
integro-differential equation to a Lorenz-like system of ordinary differential
equations~\cite{Durey2020lorenz,Valani2022,phdthesismolacek}.

We model the external landscape as an array of $N$ identical Gaussian barriers,
\begin{equation}
\label{eq:potential}
V(x)=\sum_{n=0}^{N-1}
V_0\exp\!\left[-\frac{(x-x_n)^2}{\sigma^2}\right],
\end{equation}
where $V_0$ and $\sigma$ are the common barrier height and width, respectively,
and $x_n$ denotes the position of the $n$th barrier. The corresponding force is
\begin{equation*}
%\label{eq:potential-force}
-\frac{dV}{dx}
=
\sum_{n=0}^{N-1}
\frac{2V_0}{\sigma^2}(x-x_n)
\exp\!\left[-\frac{(x-x_n)^2}{\sigma^2}\right].
\end{equation*}
The same potential form is used for both the periodic and disordered systems.
For the periodic landscape, the barriers are equally spaced,
%\begin{equation*}
%\label{eq:periodic-spacing}
$x_n=n\lambda$,
%\end{equation*}
where $\lambda$ is the lattice spacing. For the disordered landscape, the
barrier height and width are unchanged, while disorder is introduced solely
through the barrier positions $x_n$, resulting in irregular nearest-neighbour
spacings.

The complete dimensional equation of motion for either landscape is therefore
\begin{align}
\label{eq:full-dimensional}
m\ddot{x}_d+D\dot{x}_d
={}&
\frac{F}{T_F}\int_{-\infty}^{t}
\sin\!\left(k_F[x_d(t)-x_d(s)]\right)
e^{-(t-s)/(T_F\mathrm{Me})}\,ds
\nonumber\\
&+
\sum_{n=0}^{N-1}
\frac{2V_0}{\sigma^2}(x_d-x_n)
\exp\!\left[-\frac{(x_d-x_n)^2}{\sigma^2}\right].
\end{align}
% Thus, the self-generated wave field and its associated memory dynamics are
% identical in the periodic and disordered systems; the two cases differ only in
% the spatial arrangement of the external Gaussian barriers. This distinction
% allows us to isolate the effect of periodicity and positional disorder acting
% directly on the WPE.

\subsection{Nondimensionalization}

We nondimensionalize the equations using the characteristic dissipative
timescale $m/D$ and the Faraday length scale $k_F^{-1}$. Introducing
\begin{equation*}
%\label{eq:scales}
t'=\frac{D}{m}t,
\qquad
x'=k_Fx,
\end{equation*}
and writing the wave-forcing amplitude as $F=k_FmgA$~\cite{Oza2013}, we define dimensionless parameters
\begin{equation*}
%\label{eq:wave-parameters}
R=\frac{k_F^2m^3gA}{D^3T_F},
\qquad
\tau=\frac{DT_F\mathrm{Me}}{m}.
\end{equation*}
Here, $R$ is a dimensionless wave-forcing amplitude, while
$\tau$ is a dimensionless memory parameter that measures the persistence of the wave memory.

For the Gaussian potential, we introduce the dimensionless barrier width,
height and position,
\begin{equation*}
%\label{eq:potential-parameters}
\sigma' = k_F\sigma,
\qquad
H=\frac{2m k_FV_0}{D^2\sigma^2},
\qquad
x_n'=k_Fx_n .
\end{equation*}
For a periodic landscape, $x_n=n\lambda$, and hence
\begin{equation*}
%\label{eq:beta}
x_n'=n\beta,
\qquad
\beta=k_F\lambda
      =\frac{2\pi\lambda}{\lambda_F},
\end{equation*}
where $\beta$ is the dimensionless spacing between neighbouring barriers.

Substituting these variables into \eqref{eq:full-dimensional}, we henceforth
drop the primes on all dimensionless variables for notational simplicity. We
also drop the subscript $d$ from the droplet position, such that
$x_d\rightarrow x$. The dimensionless equation of motion then becomes
\begin{align}
\label{eq:nondim-general}
\ddot{x}+\dot{x}
={}&R\int_{-\infty}^{t}
\sin\!\left[x(t)-x(s)\right]
e^{-(t-s)/\tau}\,ds
+
H\sum_{n=0}^{N-1}
(x-x_n)
\exp\!\left[-\frac{(x-x_n)^2}{\sigma^2}\right].
\end{align}
Hereafter, $x$, $t$, $\sigma$ and $x_n$ denote dimensionless quantities, with
$x(t)$ representing the dimensionless droplet position. The first term on the right-hand side represents the
history-dependent wave force, while the second represents the external
Gaussian landscape.
% For the periodic system, $x_n=n\beta$, so that
% \begin{align}
% \label{eq:nondim-periodic}
% \ddot{x}+\dot{x}
% ={}&R\int_{-\infty}^{t}
% \sin\!\left[x(t)-x(s)\right]
% e^{-(t-s)/\tau}\,ds
% +
% H\sum_{n=0}^{N-1}
% (x-n\beta)
% \exp\!\left[-\frac{(x-n\beta)^2}{\sigma^2}\right].
% \end{align}
% For the disordered system, the same equation applies, but the barrier
% positions $x_n$ are irregularly spaced.
Thus, $R$ and $\tau$ control the
intrinsic wave--particle dynamics, $H$ and $\sigma$ characterize the
individual Gaussian barriers, and the set $\{x_n\}$ determines the
spatial structure of the external landscape.

\subsection{Transformation to a Lorenz-like system}

Although \eqref{eq:nondim-general} can be integrated directly, evaluating the
memory integral requires retaining the particle's trajectory history. For the
sinusoidal wave form chosen above, this nonlocal dynamics can instead be
represented exactly by a finite-dimensional system of ordinary differential
equations~\cite{Durey2020lorenz,Valani2022}. We introduce the particle velocity
%\begin{equation}
%\label{eq:X-def}
$X=\dot{x}$,
%\end{equation}
together with two variables describing the memory of the self-generated wave
field,
\begin{align*}
%\label{eq:YZ-def}
Y&=R\int_{-\infty}^{t}
\sin[x(t)-x(s)]e^{-(t-s)/\tau}\,ds,\qquad
Z=R\int_{-\infty}^{t}
\cos[x(t)-x(s)]e^{-(t-s)/\tau}\,ds.
\end{align*}
Here, $Y$ is the wave-memory force appearing directly in the particle equation
of motion, while $Z$ represents the complementary component of the accumulated
wave field.

Differentiating these variables with respect to time and applying Leibniz's
rule gives
\begin{equation*}
%\label{eq:YZ-evolution}
\dot{Y}=XZ-\frac{Y}{\tau},
\qquad
\dot{Z}=R-XY-\frac{Z}{\tau}.
\end{equation*}
Thus, the integro-differential equation is exactly equivalent to the
four-dimensional autonomous system
\begin{align}
\label{eq:lorenzlike}
\dot{x}&=X, \nonumber\\
\dot{X}&=Y-X+G(x), \nonumber\\
\dot{Y}&=XZ-\frac{Y}{\tau},\\
\dot{Z}&=R-XY-\frac{Z}{\tau}, \nonumber
\end{align}
where the external force is
\begin{equation}
\label{eq:G}
G(x)=
H\sum_{n=0}^{N-1}
(x-x_n)
\exp\!\left[-\frac{(x-x_n)^2}{\sigma^2}\right].
\end{equation}

The same dynamical system therefore describes both external landscapes
considered here. For the periodic case, $x_n=n\beta$, giving
\begin{equation}
\label{eq:G-periodic}
G_{\mathrm{p}}(x)=
H\sum_{n=0}^{N-1}
(x-n\beta)
\exp\!\left[-\frac{(x-n\beta)^2}{\sigma^2}\right],
\end{equation}
whereas for the disordered case the positions $x_n$ are irregularly spaced
while the barrier height and width remain fixed. Hence, periodicity or disorder
enters the dynamics solely through the external forcing $G(x)$; the intrinsic
wave--particle dynamics governed by $(X,Y,Z)$ are unchanged.

In the absence of an external potential, $G(x)=0$, and Eq.~\eqref{eq:lorenzlike} reduces to the Lorenz-like system previously obtained for a free one-dimensional WPE~\cite{Durey2020lorenz,ValaniUnsteady,Valani2022}. Related Lorenz-like models have also been used to investigate WPE dynamics in sinusoidal periodic potentials, revealing multistability, complex dynamical states and interference-like transport phenomena~\cite{Perks2023}. Here, we consider arrays of localized Gaussian barriers, providing a common framework for investigating transport through periodic and positionally disordered landscapes.

\section{Steady states and linear stability analysis}\label{sec:periodic-stability}

We first characterize the stationary states of the WPE in the periodic
Gaussian landscape and determine their linear stability. Throughout this
section, we consider the periodic forcing $G_{\mathrm p}(x)$ defined in
\eqref{eq:G-periodic}.

\subsection{Stationary states}

A fixed point of \eqref{eq:lorenzlike} satisfies
$\dot{x}=\dot{X}=\dot{Y}=\dot{Z}=0$. It follows that
\begin{equation}
\label{eq:fixed-conditions}
X=0,\qquad
Y=0,\qquad
Z=\tau R,\qquad
G_{\mathrm p}(x_s)=0.
\end{equation}
The stationary states therefore take the form
\begin{equation}
\label{eq:fixed-points}
(x,X,Y,Z)=(x_s,0,0,\tau R),
\end{equation}
where $x_s$ is a zero of the external Gaussian force.

For an infinite periodic array, symmetry gives two families of fixed points:
those located at the centres of the Gaussian barriers and those located
midway between neighbouring barriers,
\begin{equation}
\label{eq:fixed-locations}
x_s=m\beta,
\qquad
x_s=\left(m+\frac{1}{2}\right)\beta,
\qquad m\in\mathbb{Z}.
\end{equation}
For the finite arrays considered numerically, these locations remain accurate
away from the boundaries when the barriers are sufficiently well separated,
$\beta\gg\sigma$. Near the ends of the array, the broken spatial symmetry
shifts the fixed points slightly from the locations in
\eqref{eq:fixed-locations}.

\subsection{Linear stability}

To determine the stability of the stationary states, we
introduce small perturbations about the fixed point
$(x_s,0,0,\tau R)$,
\begin{equation*}
(x,X,Y,Z)
=
(x_s,0,0,\tau R)
+\varepsilon(x_1,X_1,Y_1,Z_1),
\qquad |\varepsilon|\ll1.
\end{equation*}
Defining the local force gradient as
\begin{equation*}
%\label{eq:S-def}
S=G_{\mathrm p}'(x_s),
\end{equation*}
where $S>0$ corresponds to a repelling force and
$S<0$ to a restoring force, linearization of
\eqref{eq:lorenzlike} gives
\begin{equation*}
%\label{eq:linear-system}
\frac{d}{dt}
\begin{bmatrix}
x_1\\ X_1\\ Y_1\\ Z_1
\end{bmatrix}
=
\begin{bmatrix}
0 & 1 & 0 & 0\\
S & -1 & 1 & 0\\
0 & \tau R & -1/\tau & 0\\
0 & 0 & 0 & -1/\tau
\end{bmatrix}
\begin{bmatrix}
x_1\\ X_1\\ Y_1\\ Z_1
\end{bmatrix}.
\end{equation*}
The eigenvalues of this Jacobian determine whether
small perturbations grow or decay. The characteristic
equation factorizes as
\begin{equation*}
%\label{eq:characteristic*}
(\lambda\tau+1)
\left[
\tau\lambda^3
+(1+\tau)\lambda^2
+(1-R\tau^2-\tau S)\lambda
-S
\right]=0.
\end{equation*}
One eigenvalue is $\lambda=-1/\tau<0$ for $\tau>0$,
so stability is determined by the remaining cubic,
\begin{equation*}
%\label{eq:stability-cubic}
P(\lambda)=
\tau\lambda^3+(1+\tau)\lambda^2+
(1-R\tau^2-\tau S)\lambda-S.
\end{equation*}

For $S>0$, we have $P(0)=-S<0$, while
$P(\lambda)\to+\infty$ as $\lambda\to+\infty$.
The cubic therefore has at least one positive real
root, making the fixed point unstable. For $S<0$,
the external force is restoring, but stability
also depends on the wave-memory parameters $R$
and $\tau$.

Applying the Routh--Hurwitz criterion~\cite{Gantmacher1959} to the cubic, whose coefficients
are
\begin{equation*}
a_3=\tau,\quad a_2=1+\tau,\quad
a_1=1-R\tau^2-\tau S,\quad a_0=-S,
\end{equation*}
requires $a_2,a_1,a_0>0$ and
$a_2a_1>a_3a_0$ for all roots to have negative
real parts. Since $\tau>0$, these conditions
reduce to
\begin{equation}
\label{eq:RH-conditions}
S<0,\qquad
(1+\tau)(1-R\tau^2)-\tau^2S>0.
\end{equation}
Thus, stability requires a restoring external force
sufficiently strong to overcome the destabilizing
influence of wave-mediated propulsion. The equality
in the second condition defines the stability
boundary for $S<0$.

We now apply this criterion to the periodic Gaussian
force,
\begin{equation*}
G_{\mathrm p}(x)
=
H\sum_{n=0}^{N-1}
(x-n\beta)
\exp\!\left[-\frac{(x-n\beta)^2}{\sigma^2}\right],
\end{equation*}
whose spatial derivative is
\begin{equation*}
%\label{eq:G-prime}
G_{\mathrm p}'(x)
=
H\sum_{n=0}^{N-1}
\left[
1-\frac{2(x-n\beta)^2}{\sigma^2}
\right]
\exp\!\left[-\frac{(x-n\beta)^2}{\sigma^2}\right].
\end{equation*}
For well-separated barriers, $\beta\gg\sigma$,
the stationary states lie approximately at barrier
centres and inter-barrier midpoints.

At a barrier centre, $x_s=m\beta$, the contribution
from the nearest Gaussian dominates, giving
\begin{equation*}
%\label{eq:S-peak}
S\simeq H>0.
\end{equation*}
Hence, barrier-centre fixed points are necessarily
unstable for positive $H$.

At an inter-barrier midpoint,
$x_s=(m+1/2)\beta$, retaining the contributions
from the two neighbouring barriers gives
\begin{equation}
\label{eq:S-trough}
S\simeq
H\left(
2-\frac{\beta^2}{\sigma^2}
\right)
\exp\!\left[-\frac{\beta^2}{4\sigma^2}\right].
\end{equation}
The force is restoring when
\begin{equation}
\label{eq:S-negative-condition}
\beta>\sqrt{2}\,\sigma.
\end{equation}
However, this condition alone does not guarantee
stability, which also depends on $R$ and $\tau$.
Substituting \eqref{eq:S-trough} into
\eqref{eq:RH-conditions} gives
\begin{equation}
\label{eq:trough-stability}
(1+\tau)(1-R\tau^2)
>
\tau^2 H
\left(
2-\frac{\beta^2}{\sigma^2}
\right)
\exp\!\left[-\frac{\beta^2}{4\sigma^2}\right],
\end{equation}
together with $\beta>\sqrt{2}\sigma$.

The equality in \eqref{eq:trough-stability}
defines the stability boundary in the
$(\beta,\tau)$ parameter space, capturing the
competition between confinement by the Gaussian
potential and the intrinsic wave-memory dynamics.

\begin{figure*}[t]
\centering
\includegraphics[width=0.85\textwidth]{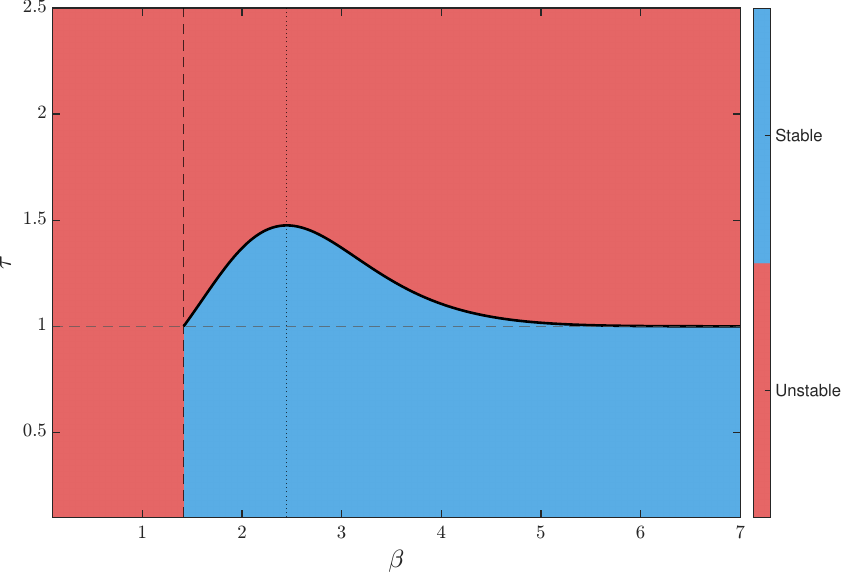}

\caption{\label{fig:stability}
Linear stability diagram of the inter-barrier fixed points in the
$(\beta,\tau)$ parameter space for $R=1$, $H=1.5$ and $\sigma=1$.
Blue and red regions indicate linearly stable and unstable states,
respectively, as determined by the Routh--Hurwitz stability
conditions using the nearest-neighbour approximation.
The solid black curve represents the analytical stability boundary
$(1+\tau)(1-R\tau^2)-\tau^2S(\beta)=0$.
The dashed vertical line at $\beta=\sqrt{2}$ marks the onset of a
restoring force at the inter-barrier fixed points, while the dotted
line at $\beta=\sqrt{6}$ indicates the spacing at which this
restoring force is strongest.
The horizontal dashed line denotes the free-WPE stability
threshold $\tau=1/\sqrt{R}=1$, which the stability boundary
approaches in the limit of large barrier spacing.}
\label{fig:stability}
\end{figure*}

\subsection{Stability diagram}

We now examine how the barrier spacing $\beta$ and
wave-memory timescale $\tau$ influence the stability
of the inter-barrier stationary states.
Figure~\ref{fig:stability} shows the stability diagram
in the $(\beta,\tau)$ parameter space for
$R=1$, $H=1.5$ and $\sigma=1$.

The diagram reveals a region of stable inter-barrier
states bounded by the solid black curve.
For $\beta<\sqrt{2}\sigma$, the local force gradient
is positive, $S>0$, and the stationary states are
necessarily unstable. For $\beta>\sqrt{2}\sigma$,
the force becomes locally restoring, allowing the
external potential to stabilize the WPE against
small perturbations. This stabilizing effect is
strongest at $\beta=\sqrt{6}\sigma$, where $S$
attains its minimum, and the stability boundary
reaches its maximum memory timescale.

To understand this behaviour, we recall that the
stationary state of a free WPE loses stability
at~\cite{Valani2024}
\begin{equation*}
%\label{eq:free-stability}
R=\frac{1}{\tau^2}.
\end{equation*}
Beyond this threshold, the free system admits
steady walking solutions,
\begin{equation*}
%\label{eq:walking}
x=x_0+Xt,\qquad
X=Y=\pm\sqrt{R-\frac{1}{\tau^2}},
\qquad
Z=\frac{1}{\tau}.
\end{equation*}
For $R=1$, the onset of walking occurs at $\tau=1$,
as indicated by the horizontal dashed line in
Fig.~\ref{fig:stability}. In the periodic Gaussian
potential, however, inter-barrier stationary states
can remain stable for $\tau>1$, as the restoring
external force counteracts the destabilizing
influence of wave-mediated propulsion.

As the barrier spacing increases beyond
$\beta=\sqrt{6}\sigma$, the restoring force weakens
exponentially, and the stability boundary approaches
the free-WPE threshold $\tau=1/\sqrt{R}$ as
$\beta\rightarrow\infty$. The non-monotonic dependence
of the stability boundary on $\beta$ therefore
reflects the competition between confinement by
the external potential and the intrinsic
memory-driven instability of the WPE.

At sufficiently high memory, the inter-barrier stationary states become unstable across the entire range of barrier spacings considered. Consequently, any confinement observed in the subsequent transport analysis cannot arise from attraction to stable stationary states, but must instead be associated with nonstationary dynamics. This provides an important distinction when interpreting trapping and localization in structured potential landscapes.

\section{Interference effects in periodic media}
\label{sec:periodic-transport}
We now turn from the stability of stationary states to the nonlinear transport of a WPE through a finite periodic array of Gaussian barriers. The scattering dynamics depend on both the incident particle state and its evolving wave memory, which influences the response to successive barriers and can give rise to transmission, reflection or trapping.

\begin{figure*}[t]
    \centering
    \includegraphics[width=0.85\textwidth]{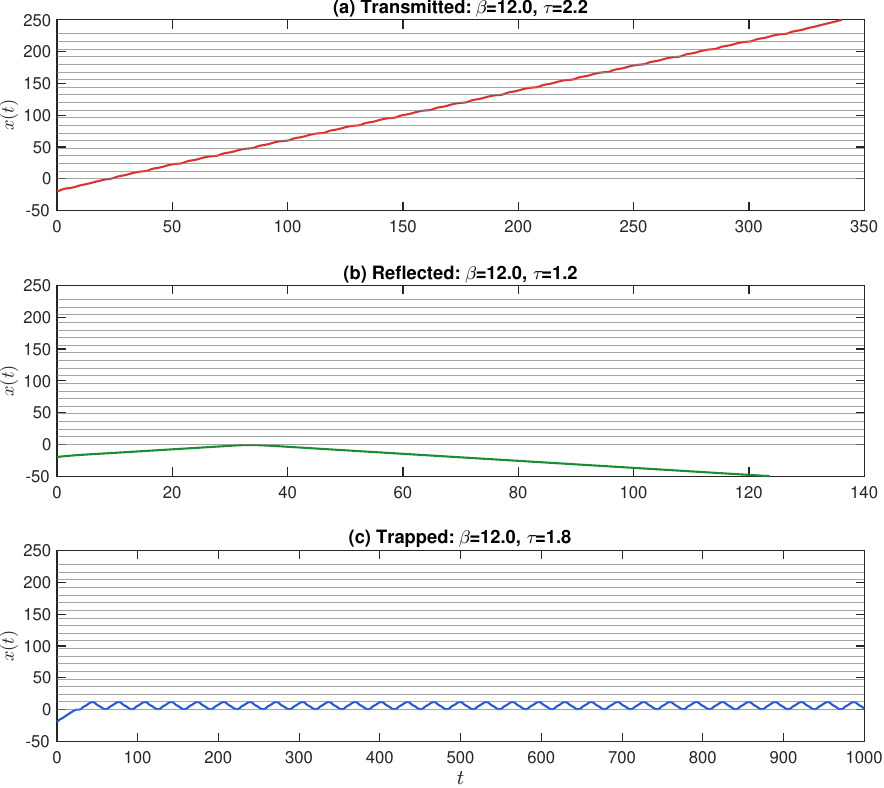}
    \caption{\label{fig:transport-trajectories}
    Representative trajectories of a wave--particle entity (WPE)
    incident on a periodic array of $N=20$ Gaussian barriers,
    illustrating three distinct transport outcomes:
    (a) transmission through the array for $\tau=2.2$,
    (b) reflection from the array for $\tau=1.2$, and
    (c) trapping within the array for $\tau=1.8$.
    The remaining parameters are fixed at $R=1$, $H=1.5$,
    $\sigma=1$ and $\beta=12$.
    Coloured curves show the dimensionless particle position
    $x(t)$ as a function of time, while the horizontal grey
    lines indicate the locations of the center $x_n$ of Gaussian barriers.
    The trajectories illustrate how changes in the wave-memory
    timescale can lead to qualitatively different transport
    outcomes, ranging from sustained propagation and reflection
    to trapping within the periodic landscape.}
\end{figure*}

\subsection{Transmission, reflection and trapping}

We consider the transport of a WPE incident on a finite
periodic array of $N$ identical Gaussian barriers separated by
a distance $\beta$. The particle is initialized outside the
array with a prescribed state $(x_0,X_0,Y_0,Z_0)$, and its
subsequent motion is obtained by numerically integrating the
Lorenz-like system in \eqref{eq:lorenzlike}. Depending on the
system parameters and initial conditions, the particle can
exhibit three distinct transport outcomes: transmission through
the array, reflection back towards the incident region, or
trapping within the potential landscape.

Figure~\ref{fig:transport-trajectories} illustrates these
behaviours for $N=20$, $R=1$, $H=1.5$, $\sigma=1$ and
$\beta=12$, with different values of the memory timescale
$\tau$. For $\tau=2.2$, the WPE propagates through the
array and is transmitted, maintaining a net positive
velocity despite its interaction with successive barriers
[Fig.~\ref{fig:transport-trajectories}(a)]. For $\tau=1.2$,
the particle initially approaches the array but subsequently
reverses direction and returns towards the incident region,
corresponding to reflection
[Fig.~\ref{fig:transport-trajectories}(b)]. In contrast,
for $\tau=1.8$, the particle remains confined near the
beginning of the array and undergoes sustained oscillatory
motion over the simulated time interval, corresponding to
a trapped state
[Fig.~\ref{fig:transport-trajectories}(c)].

These distinct outcomes highlight the important role of
path memory in determining transport through the periodic
landscape. The interaction with each Gaussian barrier depends
not only on the instantaneous position and velocity of the
particle but also on the evolving wave-memory variables
$Y$ and $Z$, which encode information about its past motion.
Consequently, changing the memory timescale can qualitatively
alter the particle's response to the same external potential,
leading to transmission, reflection or trapping.
We next investigate how these outcomes are distributed across
the parameter space of barrier spacing and memory timescale.

\begin{figure*}[t]
    \centering
    \includegraphics[width=0.95\textwidth]{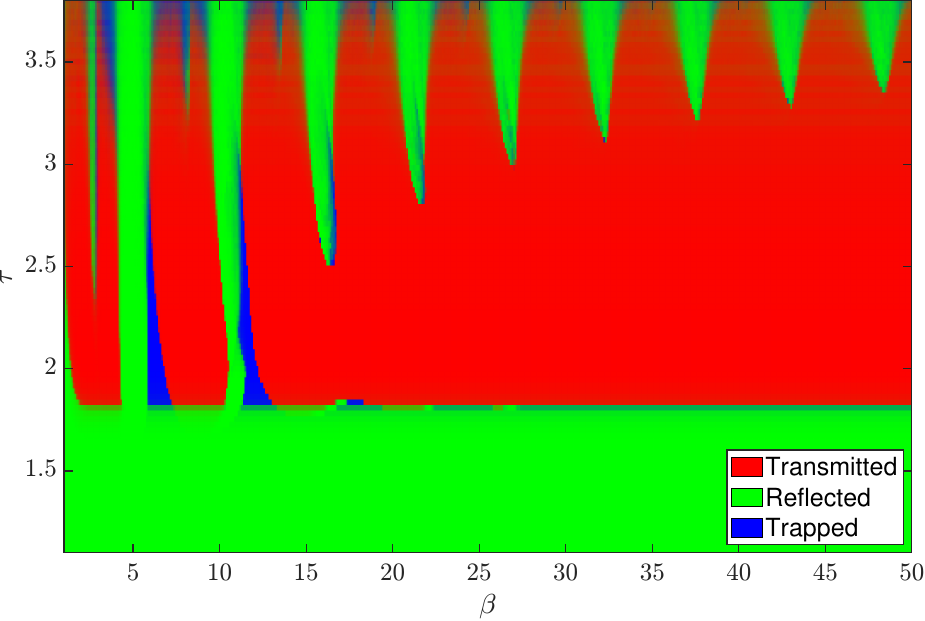}
    \caption{\label{fig:transport-probability}
    Transport probabilities of a wave--particle entity (WPE)
    incident on a periodic array of $N=20$ Gaussian barriers
    in the $(\beta,\tau)$ parameter space, for $R=1$,
    $H=1.5$ and $\sigma=1$.
    At each parameter pair, an ensemble of $400$ trajectories
    is initialized using a uniform grid of initial positions
    $x_0\in[-30,-10]$ and velocities $X_0\in[0.1,6]$,
    with $Y_0=Z_0=0$.
    The red, green and blue colour channels represent the
    probabilities of transmission, reflection and finite-time
    trapping, respectively, with mixed colours indicating
    the coexistence of multiple transport outcomes.
    The diagram reveals alternating bands of enhanced
    transmission and reflection as the barrier spacing
    $\beta$ is varied, particularly at larger memory
    timescales $\tau$, together with narrower trapping
    regions. These structures suggest an interplay between
    the intrinsic memory-driven dynamics of the WPE and
    the spatial periodicity of the external potential.}
\end{figure*}

\subsection{Transport probabilities and interference effects}

To characterize transport through the periodic Gaussian array, we
consider an ensemble of WPE trajectories with varying initial
positions and velocities. For each parameter pair $(\beta,\tau)$,
we numerically integrate the Lorenz-like system and classify the
resulting trajectories as transmitted, reflected or trapped.
The corresponding probabilities are defined as
\begin{equation}
\label{eq:transport-probabilities}
P_T=\frac{N_T}{N_{\mathrm{ens}}},\qquad
P_R=\frac{N_R}{N_{\mathrm{ens}}},\qquad
P_{\mathrm{trap}}=\frac{N_{\mathrm{trap}}}{N_{\mathrm{ens}}},
\end{equation}
where $N_T$, $N_R$ and $N_{\mathrm{trap}}$ are the numbers of
trajectories exhibiting each outcome, and $N_{\mathrm{ens}}$
is the total ensemble size.

Figure~\ref{fig:transport-probability} shows the resulting
transport probabilities in the $(\beta,\tau)$ parameter
space.
At each parameter pair, an ensemble of $400$ trajectories
is sampled from a uniform grid of initial positions
$x_0\in[-30,-10]$ and velocities $X_0\in[0.1,6]$,
with $Y_0=Z_0=0$. The red, green and blue colour
channels represent transmission, reflection and trapping probabilities, respectively.

The probability map reveals a strong dependence of transport
on both the barrier spacing and memory timescale. At lower memory timescales, wave-mediated propulsion is relatively weak, and the particle lacks sufficient speed to overcome the Gaussian barriers, resulting in reflection across most of the parameter space. As $\tau$ increases, transmission becomes
increasingly prominent, but its dependence on $\beta$ is
highly non-monotonic. In particular, alternating bands of
enhanced transmission and reflection emerge as the barrier
spacing is varied, with narrower regions of trapping
appearing near some of the transitions. The persistence
of these bands over a range of memory timescales suggests
that the transport behaviour is influenced by the spatial
periodicity of the external potential rather than solely
by the height of individual barriers.

The alternating transmission and reflection bands can be understood through the intrinsic oscillatory dynamics of the WPE and their interaction with the periodic Gaussian array. In the absence of external forcing, the Lorenz-like system admits steady walking solutions with velocity $X_s=\pm\sqrt{R-1/\tau^2}$. At sufficiently high memory, perturbations about the steady-walking states, such as those introduced by the localized Gaussian barriers, induce oscillatory relaxation in the particle velocity and associated wave-memory variables. For small perturbations, the linearized free-WPE dynamics yield an approximate angular frequency $\omega_{\mathrm{osc}}\simeq\sqrt{R+1/\tau}$~\cite{Durey2020,Valani2026}. Since the particle propagates with a mean speed approximately equal to $|X_s|$, these temporal oscillations correspond to a characteristic spatial wavelength
\begin{equation}
\label{eq:velocity-wavelength}
\lambda_{\mathrm{osc}}
\approx \frac{2\pi |X_s|}{\omega_{\mathrm{osc}}}
\simeq 2\pi\sqrt{\frac{R-1/\tau^2}{R+1/\tau}}.
\end{equation}
For $R=1$ and $\tau=3.8$, this estimate gives $\lambda_{\mathrm{osc}}\simeq5.5$, in close agreement with the numerically observed spacing $\Delta\beta\simeq5.55$ between successive reflection bands in Fig.~\ref{fig:transport-probability}.

This agreement provides a dynamical explanation for the alternating transmission and reflection bands. Each encounter with a Gaussian barrier perturbs the WPE from its steady-walking state, exciting oscillations in the particle velocity and wave-memory variables. As the particle travels towards the next barrier, these oscillations evolve, so that the subsequent interaction depends on their phase at the time of encounter. Assuming that the particle propagates at approximately the steady-walking speed $|X_s|$, the time between successive barriers is $T_{\mathrm{enc}}\simeq\beta/|X_s|$. The corresponding phase advance is
\begin{equation}
\label{eq:phase-advance}
\Delta\phi
\simeq
\omega_{\mathrm{osc}}T_{\mathrm{enc}}
=
\frac{2\pi\beta}{\lambda_{\mathrm{osc}}}.
\end{equation}
Increasing the barrier spacing by one oscillation wavelength changes the phase advance by $2\pi$, approximately restoring the same phase relationship between successive encounters. Depending on this phase, the wave-memory response can either enhance or hinder forward propagation, leading to alternating bands of transmission and reflection as $\beta$ is varied.

These results demonstrate how the intrinsic memory-driven dynamics of the WPE, coupled to a periodic external potential, give rise to interference-like transport. Beyond transmission and reflection, the system also supports trapping, where particles remain confined in the periodic potential. The periodic Gaussian array thus exhibits a rich range of transport behaviours governed by memory and barrier spacing, highlighting the role of nonlinear dynamics in generating wave-like phenomena in classical active systems.

% \subsection{Phase-space interpretation}

% To understand the dynamical origin of the different scattering outcomes, we examine the evolution of the Lorenz-like variables $(X,Y,Z)$ alongside the particle position. The wave-memory variables encode the history-dependent propulsion force and provide a connection between the observed transport behaviour and the underlying nonlinear dynamics.

% In particular, transmitted and reflected trajectories may be associated with different transient excursions through phase space, while trapped trajectories may approach stable stationary states or remain confined to bounded oscillatory dynamics. Comparing these trajectories provides a means of distinguishing trapping caused by convergence to a stationary attractor from long-lived transient confinement.

% The resulting phase-space analysis will allow us to relate the statistical transport patterns to the intrinsic dynamical states of the memory-driven WPE and clarify the mechanism responsible for interference-like transport through the periodic Gaussian array.

\section{Anomalous localization in disordered media}
\label{sec:disorder}

Having established interference-like transport in a periodic Gaussian array, we now investigate how positional disorder modifies the dynamics of the memory-driven WPE. In contrast to conventional Anderson localization, where disorder acts on a propagating wave, the present model introduces disorder directly through the external force acting on the particle, while leaving its self-generated wave field unchanged. This provides a controlled setting for examining whether the internal memory-driven dynamics can generate localization in a disordered classical system.

\subsection{Disordered Gaussian landscapes}

We introduce positional disorder by randomly displacing the
centres of the Gaussian barriers from their periodic
locations, while keeping their heights and widths fixed.
The position of the $n$th barrier is given by
\begin{equation}
\label{eq:disordered-centres}
x_n=n\beta+\delta_n,
\end{equation}
where $\beta$ is the mean lattice spacing and
$\delta_n$ is an independent random displacement drawn
from a uniform distribution,
\begin{equation*}
%\label{eq:disorder-distribution}
\delta_n\sim
\mathcal{U}\left(
-\frac{a\beta}{2},
\frac{a\beta}{2}
\right).
\end{equation*}
Here, $a$ controls the disorder strength, with $a=0$
corresponding to the periodic array. The external
force therefore becomes
\begin{equation}
\label{eq:disordered-force}
G_{\mathrm{dis}}(x)=
H\sum_{n=0}^{N-1}
(x-x_n)
\exp\left[
-\frac{(x-x_n)^2}{\sigma^2}
\right].
\end{equation}
Thus, disorder acts solely through the spatial
arrangement of the Gaussian barriers, leaving the
intrinsic wave-memory dynamics unchanged.

\begin{figure*}[t]
    \centering
    \includegraphics[width=0.95\textwidth]{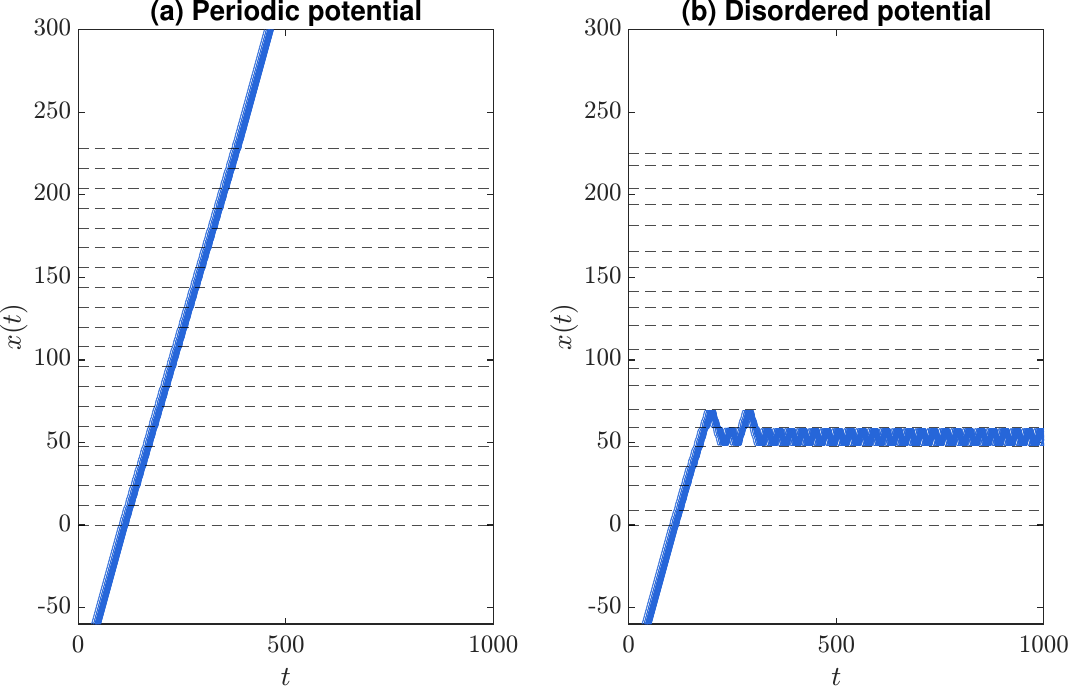}
    \caption{\label{fig:periodic-disordered-transport}
    Comparison of WPE ensemble trajectories in
    (a) periodic and (b) positionally disordered
    Gaussian potential landscapes.
    Both arrays contain $N=20$ identical Gaussian barriers
    with mean spacing $\beta=12$, height parameter
    $H=1.5$ and width $\sigma=1$, with WPE parameters
    $R=1$ and $\tau=2.5$.
    In the disordered landscape, barrier centres are
    independently displaced from their periodic positions
    according to
    $\delta_n\sim\mathcal{U}(-a\beta/2,a\beta/2)$,
    with disorder strength $a=0.5$.
    The blue curves represent an ensemble of $50$
    trajectories initialized with Gaussian-distributed
    positions $x_0\sim\mathcal{N}(-100,5^2)$ and
    velocities
    $X_0\sim\mathcal{N}(\sqrt{1-\tau^{-2}},0.5^2)$,
    with $Y_0=Z_0=0$.
    Horizontal dashed lines indicate the barrier
    positions.
    While the periodic array supports sustained
    forward propagation, the disordered array produces
    pronounced suppression of transport and long-lived
    spatial confinement over the simulated interval
    $0\leq t\leq1000$.}
\end{figure*}

\subsection{Disorder-induced suppression of transport}

We investigate the effect of positional disorder by comparing ensembles of WPE trajectories in periodic and disordered Gaussian arrays, keeping the individual barrier parameters, intrinsic WPE dynamics and initial conditions identical. Figure~\ref{fig:periodic-disordered-transport} shows the evolution of $50$ trajectories for arrays containing $N=20$ barriers with mean spacing $\beta=12$, and parameters $R=1$, $\tau=2.5$, $H=1.5$ and $\sigma=1$. The initial positions and velocities are Gaussian distributed, centred at $x_0=-100$ and the steady-walking speed $X_s=\sqrt{R-1/\tau^2}$, respectively, with $Y_0=Z_0=0$.

In the periodic array [Fig.~\ref{fig:periodic-disordered-transport}(a)], the WPEs propagate through successive barriers, exhibiting sustained forward motion. In contrast, positional disorder of strength $a=0.5$ strongly suppresses propagation [Fig.~\ref{fig:periodic-disordered-transport}(b)]. After entering the disordered landscape, the trajectories become confined to a relatively narrow spatial region, where they remain throughout the simulated interval. This striking difference demonstrates how disorder in the barrier arrangement alone can transform extended transport into long-lived confinement.

The suppression of transport reflects the sensitivity of the WPE to the spatial sequence of barrier encounters, which continually perturbs its internal wave-memory dynamics. Whereas periodic spacing produces a regular sequence of interactions, disorder disrupts this spatial organization and substantially limits particle propagation. The resulting confinement provides a active counterpart to disorder-induced localization in wave systems and motivates a statistical investigation of transport across independent disorder realizations.

\begin{figure*}[t]
    \centering
    \includegraphics[width=0.85\textwidth]{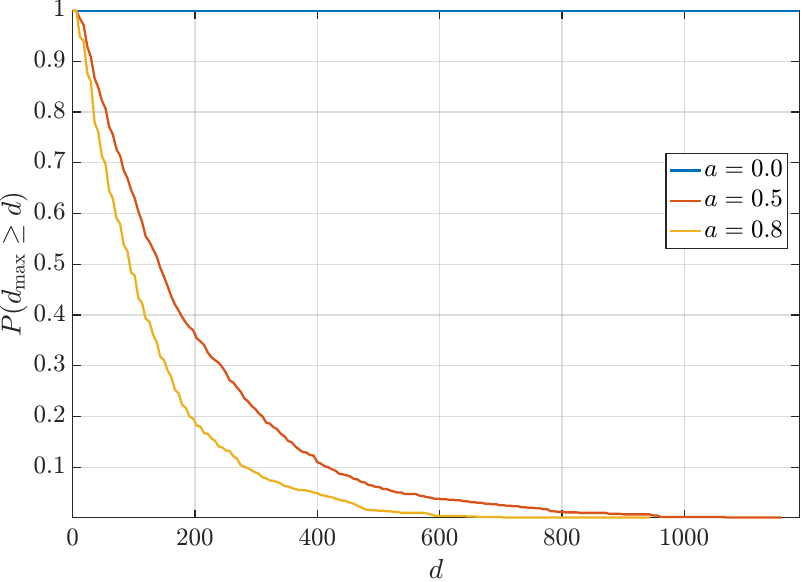}
    \caption{\label{fig:penetration-probability}
    Penetration probability of a memory-driven wave--particle
    entity (WPE) through periodic and positionally disordered
    Gaussian barrier arrays. The probability
    $P(d_{\max}\geq d)$ represents the fraction of trajectories
    that penetrate at least a distance $d$ beyond the beginning
    of the array, where $d_{\max}$ is the maximum position
    reached during the simulation.
    The arrays contain $N=100$ Gaussian barriers with mean
    spacing $\beta=12$, height parameter $H=1.5$ and
    width $\sigma=1$, with WPE parameters $R=1$ and
    $\tau=2.5$. Positional disorder is introduced through
    independent random displacements of the barrier centres,
    $\delta_n\sim\mathcal{U}(-a\beta/2,a\beta/2)$,
    for disorder strengths $a=0$, $0.5$ and $0.8$.
    For each nonzero disorder strength, the penetration
    probability is calculated over $1000$ independent
    disorder realizations using the same initial WPE state,
    with $Y_0=Z_0=0$ and simulation time $T_{\max}=2000$.
    The periodic array ($a=0$) supports propagation across
    the full landscape, whereas the disordered arrays exhibit
    a pronounced decay in penetration probability with
    distance. Increasing the disorder strength leads to
    more rapid decay, demonstrating systematic suppression
    of long-range transport by positional disorder.}
\end{figure*}

The results in Fig.~\ref{fig:periodic-disordered-transport}
demonstrate pronounced spatial confinement in a particular
disorder realization. To establish whether this suppression
of transport persists across different realizations of the
disordered landscape, we next examine the statistics of
particle penetration into the Gaussian array.

\subsection{Penetration statistics and disorder-induced transport suppression}

To quantify the influence of positional disorder on
long-range transport, we consider the maximum penetration
depth attained by a WPE incident on the Gaussian array,
\begin{equation*}
%\label{eq:penetration-depth}
d_{\max}=\max\left\{0,\max_{0\leq t\leq T_{\max}}x(t)\right\},
\end{equation*}
where the array begins at $x=0$ and $T_{\max}$ is the
total simulation time. We then define the penetration
probability $P(d_{\max}\geq d)$ as the fraction of
trajectories that reach at least a distance $d$ into
the array. Unlike the mean-square displacement, which
can be dominated by a small fraction of trajectories
that propagate over large distances, this measure
directly characterizes the probability of penetrating
a given distance into the potential landscape.

Figure~\ref{fig:penetration-probability} shows the
penetration probability for periodic and disordered
Gaussian arrays with disorder strengths $a=0$, $0.5$
and $0.8$. For each nonzero disorder strength, the
statistics are obtained from $1000$ independent
disorder realizations, with the same initial particle
state and identical WPE and barrier parameters.
In the periodic case, the particle propagates through
the entire array, and the penetration probability
remains unity over the range considered. In contrast,
the disordered landscapes exhibit a pronounced decay
in penetration probability with increasing distance.
Furthermore, the decay becomes progressively stronger
as the disorder strength increases, with the $a=0.8$
landscape exhibiting substantially shorter penetration
distances than the $a=0.5$ case.

The systematic decay of penetration probability
demonstrates that positional disorder suppresses
long-range propagation of the memory-driven WPE.
Importantly, this suppression occurs even though
the individual Gaussian barriers and the intrinsic
wave-memory dynamics remain unchanged. %The resulting
%behaviour is consistent with disorder-induced
%localization of particle transport and highlights
%the role of the spatial arrangement of external
%barriers in determining the extent of propagation.

The decay of $P(d_{\max}\geq d)$ also provides a
natural means of defining a characteristic penetration
length. If the probability exhibits an approximately
exponential dependence over an appropriate spatial
range,
\begin{equation}
\label{eq:penetration-decay}
P(d_{\max}\geq d)\sim
\exp\left(-\frac{d}{\ell_{\mathrm{pen}}}\right),
\end{equation}
the parameter $\ell_{\mathrm{pen}}$ characterizes
the distance over which particle penetration is
suppressed. Such a length scale provides a useful
quantitative measure for comparing different disorder
strengths. %While the observed decay establishes
%disorder-dependent suppression of transport, its
%relationship to Anderson-like localization requires
%further consideration of the underlying confinement
%mechanism.

\begin{figure*}[t]
    \centering
    \includegraphics[width=0.85\textwidth]{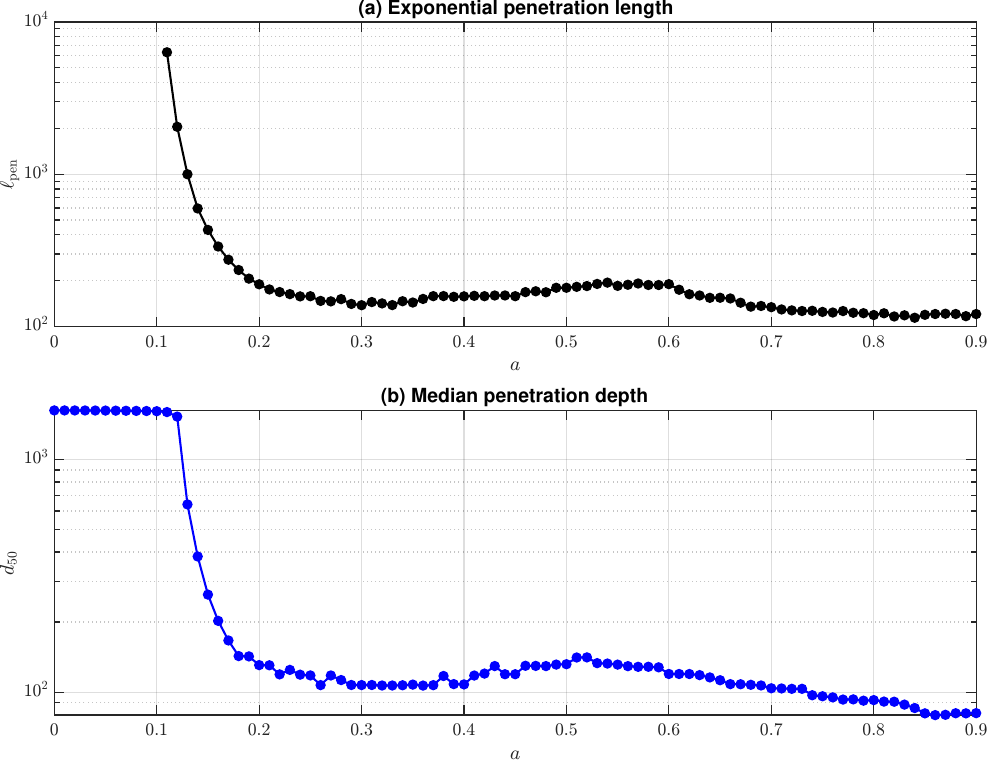}
    \caption{\label{fig:penetration-length}
    Dependence of the characteristic penetration distance
    of a memory-driven wave--particle entity (WPE) on the
    positional disorder strength $a$.
    (a) Exponential penetration length $\ell_{\mathrm{pen}}$,
    obtained by fitting the penetration probability to
    $P(d_{\max}\geq d)\propto
    \exp(-d/\ell_{\mathrm{pen}})$.
    (b) Median penetration depth $d_{50}$, defined as
    the median of the maximum penetration distances
    across disorder realizations.
    The Gaussian arrays contain $N=100$ barriers with
    mean spacing $\beta=12$, height parameter $H=1.5$
    and width $\sigma=1$, with WPE parameters $R=1$
    and $\tau=2.5$.
    Barrier centres are independently displaced according
    to $\delta_n\sim\mathcal{U}(-a\beta/2,a\beta/2)$,
    with $a$ varied from $0$ to $0.9$.
    For each disorder strength, the statistics are
    calculated from $1000$ independent disorder
    realizations using the same initial particle state,
    with $Y_0=0$, $Z_0=0$, and integration time
    $T_{\max}=2000$.
    Both measures reveal a substantial reduction in
    penetration distance upon introducing disorder,
    with the median penetration depth exhibiting a
    particularly sharp decrease at weak disorder.
}
\end{figure*}

To quantify the dependence of transport suppression on disorder
strength, we extract two characteristic length scales from the
penetration statistics: (i) the exponential penetration length
$\ell_{\mathrm{pen}}$, obtained by fitting the decay of
$P(d_{\max}\geq d)$ using Eq.~\eqref{eq:penetration-decay},
and (ii) the median penetration depth $d_{50}$, defined as the
distance reached by at least half of the trajectories.
While $\ell_{\mathrm{pen}}$ characterizes the spatial decay
of the penetration probability, $d_{50}$ provides a
complementary measure that does not assume a particular
functional form.

Figure~\ref{fig:penetration-length} shows how the characteristic penetration length $\ell_{\mathrm{pen}}$ and median penetration depth $d_{50}$ vary with disorder strength $a$. Both measures exhibit a sharp reduction as disorder is introduced. At weak disorder, the median penetration depth remains comparable to the array length, indicating that most trajectories propagate through much of the landscape. However, as $a$ increases beyond approximately $0.1$, both length scales decrease rapidly, signalling a pronounced crossover from extended propagation to strongly suppressed transport. For $a\gtrsim0.2$, the median penetration depth remains substantially smaller than the array length, indicating that most trajectories penetrate only a limited distance into the disordered medium.

Beyond this initial reduction, both measures exhibit a weaker, non-monotonic dependence on disorder strength, including a modest increase around $a\simeq0.5$. Nevertheless, the penetration distances remain strongly suppressed compared with the weak-disorder regime. At sufficiently small $a$, where most trajectories traverse the finite array, the penetration probability does not exhibit a well-resolved decay, preventing a reliable extraction of $\ell_{\mathrm{pen}}$. These results demonstrate that even relatively weak positional disorder can substantially inhibit long-range transport of the WPE. %The emergence of finite characteristic penetration distances provides quantitative evidence of disorder-induced confinement, arising solely from changes in the spatial arrangement of the external barriers while the intrinsic wave-memory dynamics remain unchanged.

\begin{figure*}[t]
    \centering
    \includegraphics[width=0.85\textwidth]{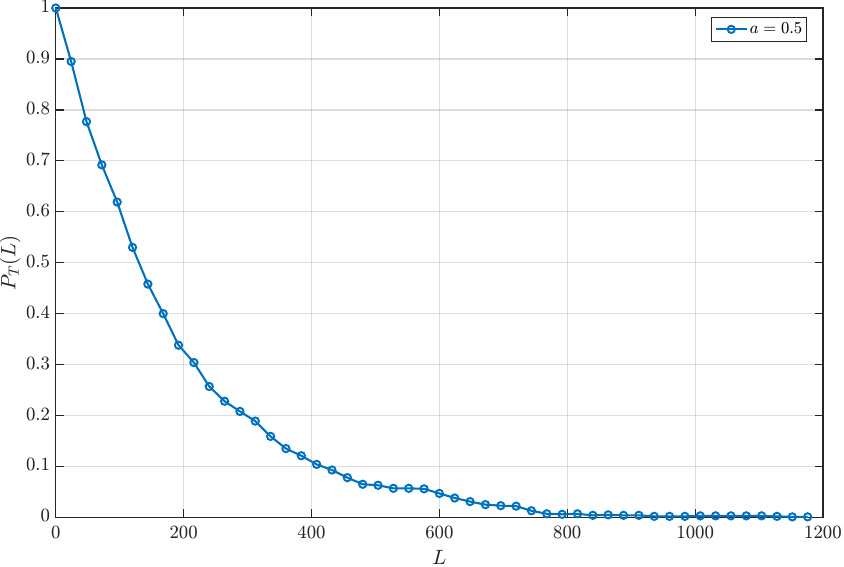}
    \caption{\label{fig:transmission-length}
    Transmission probability $P_T(L)$ of a memory-driven
    wave--particle entity (WPE) through positionally
    disordered Gaussian barrier arrays as a function of
    array length $L=(N-1)\beta$.
    The number of barriers is varied from $N=1$ to
    $N=100$ in increments of two, with mean spacing
    $\beta=12$, height parameter $H=1.5$ and width
    $\sigma=1$. The WPE parameters are $R=1$ and
    $\tau=2.5$, and the disorder strength is fixed at
    $a=0.5$, with barrier centres independently displaced
    according to
    $\delta_n\sim\mathcal{U}(-a\beta/2,a\beta/2)$.
    For each array length, the transmission probability
    is calculated over $1000$ independent disorder
    realizations using the same initial particle state,
    with $Y_0=Z_0=0$ and integration time
    $T_{\max}=2000$.
    Transmission is defined by the particle reaching
    $x\geq L+\beta$ during the simulation.
    The transmission probability decreases strongly
    with increasing array length, exhibiting an
    approximately exponential attenuation,
    $P_T(L)\propto\exp(-L/\xi_{\mathrm{att}})$,
    with a fitted characteristic attenuation length
    $\xi_{\mathrm{att}}\approx188$.
    This behaviour demonstrates the progressive
    suppression of long-range transport as the
    disordered landscape becomes longer.}
\end{figure*}

\subsection{Exponential attenuation of transmission in disordered media}

To further quantify the suppression of long-range transport,
we investigate how the transmission probability depends on
the length of the disordered Gaussian array. While the
penetration statistics characterize the maximum distance
reached by a WPE within a given landscape, the transmission
probability provides a complementary measure of the
likelihood of traversing an array of increasing length.

We vary the number of Gaussian barriers $N$ while keeping
their mean spacing $\beta$ and individual barrier parameters
fixed. The corresponding array length is
$L=(N-1)\beta$. For each value of $L$, we calculate the
transmission probability $P_T(L)$ by averaging over
independent realizations of the positional disorder.
A trajectory is classified as transmitted if it reaches beyond the final barrier during the simulation.

Figure~\ref{fig:transmission-length} shows the resulting
transmission probability as a function of array length
for disorder strength $a=0.5$. The transmission
probability decreases markedly as the number of barriers
increases, approaching zero for sufficiently long arrays.
Despite fluctuations associated with individual disorder
realizations, the overall decay is approximately
exponential and can be characterized by
\begin{equation}
\label{eq:transmission-attenuation}
P_T(L)\sim A\exp\left(-\frac{L}{\xi_{\mathrm{att}}}\right),
\end{equation}
where $A$ is a prefactor and $\xi_{\mathrm{att}}$ is the
characteristic attenuation length. Fitting the numerical
results gives
%\begin{equation}
%\label{eq:attenuation-length}
$\xi_{\mathrm{att}}\simeq 188$.
%\end{equation}

The emergence of a finite attenuation length demonstrates
that the probability of traversing the disordered landscape
decreases systematically with its spatial extent. This
result complements the penetration statistics in
Fig.~\ref{fig:penetration-length},
which show that increasing positional disorder reduces
the characteristic distance reached by the WPE.
Together, these results establish
a finite penetration distance within a disordered
landscape and an approximately exponential reduction
in transmission probability with increasing array length.

The exponential attenuation is reminiscent of transport
suppression associated with Anderson localization in
disordered wave systems~\cite{Anderson1958,Wiersma1997}. In the present model, however,
the disorder acts directly on a classical particle,
while the self-generated wave forms and its memory
dynamics remain unchanged. The resulting attenuation
therefore demonstrates how positional disorder, coupled
to the internal wave-memory dynamics of the WPE, can
strongly suppress long-range propagation. %Although
%exponential attenuation alone does not uniquely establish
%an Anderson-localization mechanism, it provides a
%quantitative signature of disorder-induced localization-like
%transport in this classical active system.

\section{Discussion and conclusion}
\label{sec:discussion}

We have investigated how path memory and external spatial
structure influence the transport of a classical
memory-driven active particle inspired from walking droplets. Using a one-dimensional
generalized pilot-wave model, we have shown that periodic
and disordered Gaussian potentials can produce transport
phenomena reminiscent of wave interference and localization.
The reduction to a Lorenz-like dynamical system provides
a tractable framework for studying these effects while
retaining the essential wave-memory dynamics. Importantly,
the external potential acts directly on the particle
without modifying its self-generated wave field.

In periodic Gaussian arrays, the competition between
wave-mediated propulsion and external confinement
determines the stability of stationary states and gives
rise to transmission, reflection and trapping.
The transport probabilities exhibit alternating bands
of enhanced transmission and reflection as the barrier
spacing is varied. The characteristic spacing of these
bands agrees closely with the spatial wavelength associated
with the particle's intrinsic velocity oscillations.
This correspondence suggests that successive barrier
encounters excite oscillations in the particle's velocity
and wave-memory variables, with their subsequent evolution
determining whether forward propagation is enhanced or
suppressed. The resulting behaviour resembles hydrodynamic
analogues of Bragg reflection observed in walking-droplet
experiments~\cite{Vandewalle2019} and complements earlier
studies of Lorenz-like WPEs in sinusoidal potentials~\cite{Perks2023}. Unlike conventional Bragg scattering,
however, the interference-like transport here arises
from the coupling between periodic forcing and the
internal oscillatory dynamics of a classical particle,
rather than interference between spatially scattered waves.

When positional disorder is introduced, long-range
propagation is strongly suppressed and particle
trajectories become spatially confined. The penetration
statistics reveal a substantial reduction in the
characteristic penetration distance with increasing
disorder strength, while the transmission probability
decreases approximately exponentially with array length.
These results demonstrate that disorder in the spatial
arrangement of otherwise identical barriers can
fundamentally alter the transport of the
active particle.

This behaviour draws a connection with Anderson
localization, in which coherent multiple scattering
suppresses wave propagation through disordered media~\cite{Anderson1958}. A hydrodynamic analogue was
recently demonstrated using walking droplets moving
over disordered submerged topography~\cite{Abraham2024}.
In those experiments, disorder modifies the
droplet-generated wave field directly, whereas in our model
it acts directly on the particle. Our findings
therefore reveal a complementary route to
localization through the interaction
between positional disorder and the intrinsic
memory-driven dynamics of the active particle.

The mechanisms identified here are not expected to be specific to the walking-droplet model considered. The essential ingredient underlying the wave-like transport is the intrinsic oscillatory response of the particle's velocity, which introduces a characteristic spatial scale governing its interaction with successive barriers. Recent work has demonstrated that such velocity oscillations and the resulting wave-like spatial statistics can also emerge in active-particle models with internal dynamics unrelated to walking droplets~\cite{Valani2026}. This suggests that similar interference effects may arise more generally in active systems exhibiting oscillatory propulsion dynamics. When combined with positional disorder, these dynamics may also provide a route to suppressed transport and spatial confinement, extending the phenomena explored here to a broader class of active particles.

Overall, our results highlight how memory-driven active particles
and external spatial structure can combine to produce
transport phenomena usually associated with wave
systems. Periodic potentials organize particle
transport into interference-like patterns, while
positional disorder suppresses long-range propagation.
These findings broaden the connection between
nonlinear active-particle dynamics and hydrodynamic
quantum analogues, demonstrating that wave-like
transport signatures can emerge even when the
external landscape acts directly on a classical
particle rather than on its self-generated wave field.

\section*{Acknowledgments}
R.V. acknowledges the support of the Leverhulme Trust [Grant No. LIP-2020-014] and the ERC Advanced Grant ActBio (funded as UKRI Frontier Research Grant EP/Y033981/1).

\bibliography{References}
\bibliographystyle{apsrev4-2}

\end{document}